\documentclass{svproc}

\usepackage{url}

\usepackage{amsmath,amssymb}
\usepackage{booktabs}
\usepackage{array}
\usepackage{graphicx}
\usepackage{cite}
\usepackage{bm}

\usepackage{algorithmic}
\usepackage{algorithm}
\usepackage{textcomp}
\usepackage[table]{xcolor}

\usepackage{fancyhdr}

\fancypagestyle{astrafirst}{
    \fancyhf{}
    \fancyhead[C]{\footnotesize\itshape
        Accepted at ASTRA 2026, IIST, Thiruvananthapuram,
        India, 4--5 June 2026}

}

\begin{document}
\mainmatter

\title{Spatial Horizon LPV-MPC for High Speed Autonomous Trajectory Tracking with Dynamic Load Transfer}

\titlerunning{Spatial-Horizon LPV-MPC for Autonomous Racing}

\author{V. Gunashekhar\and
        Varun Shukla\and
        Abhimanyu Pratap Singh\and
        Sidhartha Kumar\and Soumyabrata Maiti\and
        Husain Kanchwala}

\authorrunning{Gunashekhar et al.}

\tocauthor{V.Gunashekhar, Varun Shukla, Abhimanyu Pratap Singh, Sidhartha Kumar, Soumyabrata Maiti, Husain Kanchwala}

\institute{%
  Centre for Automotive Research and Tribology (CART),\\
  Indian Institute of Technology Delhi, New Delhi 110016, India\\
  \email{v.cty7567@alumni.iitd.ac.in}}

\maketitle

\thispagestyle{astrafirst}

\begin{abstract}
Autonomous trajectory tracking at the handling limit simultaneously demands model
fidelity and real-time capabilities. Kinematic Model Predictive control (KMPC) degrades above 4\,m/s, while Nonlinear MPC (NMPC) is too slow for 50\,Hz embedded control. We propose a spatial-horizon Linear Parameter-Varying MPC (LPV-MPC) that schedules load-dependent tyre cornering stiffnesses from measured longitudinal acceleration, preserving a convex QP whilst capturing dynamic tyre forces. The predictive horizon is parameterised in arc-length, eliminating temporal mis-registration and curvature-induced index-jumping. The framework is validated over 14 steady-state laps (97\,s) in the F1TENTH Gym simulator, the framework achieves a mean cross-track error of 2.55\,cm at a peak speed of 7.73\,m/s, a mean SQP-RTI solve time of 0.81\,ms (4.1\,\% of the 20\,ms budget), and zero hard-constraint violations.

\end{abstract}

\section{Introduction}
High-speed autonomous racing controllers operate at the tyre's friction ceiling while simultaneously satisfying hard real-time constraints. Various path-tracking algorithms are available in the literature \cite{kanchwala_1}. MPC-based control scheme is routinely employed owing to it's capability to predict future states; constraint handling; multi-variable optimisation; and handle complex dynamics \cite{kanchwala_2, kanchwala_mpc}. 

KMPC \cite{kuhne2004model} loses accuracy above 4\,m/s as lateral slip and load transfer start dominating plant dynamics. NMPC \cite{kanchwala_3, batkovic2020robust} restores fidelity at the cost of NLP iterations cannot reliably meet a 50\,Hz budget. LTV-MPC \cite{katriniok2011ltv, katriniok2013optimal} resolves this by scheduling matrices on a \emph{pre-planned} reference using the \emph{measured} scheduling vector $\rho_k$. This results in a convex quadratic problem that adapts to true plant state. We start with the dynamic bicycle model with continuous load-transfer scheduling of tyre cornering  \cite{kanchwala_DLT}. Next we propose a spatial arc-length horizon eliminating temporal artefacts \cite{arc}. This is followed by a 14-lap simulation validation via open source ACADOS SQP-RTI at 50\,Hz \cite{acados} and development of a fully open source codebase.

\section{Vehicle Modelling}\label{sec:vehicle}
\subsection{Simulation Environment}
All experiments are performed in F1TENTH Gym simulator \cite{f1tenth_sim, f1tenth_gym}. This is a physics-enabled race environment modelling a 1/10th-scale vehicle with a 100\,Hz integration timestep. The controller operates at 50\,Hz via an AckermannDriveStamped interface. The map used is a custom indoor laboratory racetrack. It features a perimeter of approximately 33.15\,m measured from odometry over laps 1-14. The track includes combined acceleration and braking zones alongside tight-radius corners that drive the vehicle into dynamic regime. The development workstation hosts an NVIDIA RTX A5000 GPU, an Intel i9-12900KF CPU, and 64\,GB DDR5-5200 RAM. Solver timing is monitored from control budget aspect.

\subsection{Dynamic Bicycle Model}
The plant is represented by a \textit{six-state} continuous-time nonlinear bicycle model as in \cite{kanchwala_4} using parameters from F1TENTH Gym \cite{f1tenth_sim} and is given by
\begin{equation}
\dot{\bm{x}} = \begin{bmatrix}
 \ddot{x}\\ \ddot{y}\\ \dot{\psi}\\ \ddot{\psi}\\ \dot{X}\\ \dot{Y}   
\end{bmatrix} = 
\begin{bmatrix}
a_{\mathrm{ctrl}} - \mu_r g - \dfrac{F_{yf}\sin\delta}{m} + \dot{\psi}\dot{y}\\[6pt]
\dfrac{F_{yr}}{m} + \dfrac{F_{yf}\cos\delta}{m} - \dot{\psi}\dot{x}\\[6pt]
\dot{\psi}\\[6pt]
\dfrac{F_{yf}\cos\delta\cdot l_f - F_{yr}l_r}{I_z}\\[6pt]
\dot{x}\cos\psi - \dot{y}\sin\psi\\[6pt]
\dot{x}\sin\psi + \dot{y}\cos\psi
\end{bmatrix}; ~ \begin{matrix}
 F_{yf} = &C_{f,\mathrm{dyn}}\Big(\delta - \dfrac{\dot{y}+\dot{\psi}l_f}{\dot{x}}\Big)\\F_{yr} = &C_{r,\mathrm{dyn}}\Big(\dfrac{\dot{\psi}l_r - \dot{y}}{\dot{x}}\Big).   
\end{matrix}
\label{eq:dynamics}
\end{equation}
The control inputs are acceleration command $a_\text{ctrl}$ and steering angle $\delta$. The rolling resistance coefficient $\mu_r \approx 0.02$. 

\subsection{Dynamic Load Transfer and LPV Scheduling}
The key novelty of the plant model is the explicit computation of axle normal forces as functions of the instantaneous commanded longitudinal acceleration $a_{\mathrm{ctrl}}$ where the dynamic cornering stiffnesses that schedule the LPV matrices are derived directly from the normal forces.
\begin{equation}\label{load_transfer}
\begin{matrix} F_{zf} = &\dfrac{mgl_r - ma_{\mathrm{ctrl}}h_{cg}}{l_f+l_r},\\&\\
F_{zr} = &\dfrac{mgl_f + ma_{\mathrm{ctrl}}h_{cg}}{l_f+l_r}
\end{matrix}; \text{~where~}\quad \begin{matrix} C_{f,\mathrm{dyn}} = &\mu_{\mathrm{road}}\,C_{Sf}\,F_{zf},\\&\\
C_{r,\mathrm{dyn}} = &\mu_{\mathrm{road}}\,C_{Sr}\,F_{zr}\end{matrix}
\end{equation}
The terms $C_{Sf}$ and $C_{Sr}$ are normalised front and rear cornering stiffness. 
This scheduling couples the LPV parameter vector $\rho_k = C_{f,\mathrm{dyn}},\,C_{r,\mathrm{dyn}}]$ directly to commanded acceleration at each control step. This provides a physics-grounded update mechanism that require no state-observer augmentation. 

\section{LPV-MPC Formulation}\label{sec:formulation}
\begin{figure}[!htbp]
  \centering
  \includegraphics[width=\textwidth]{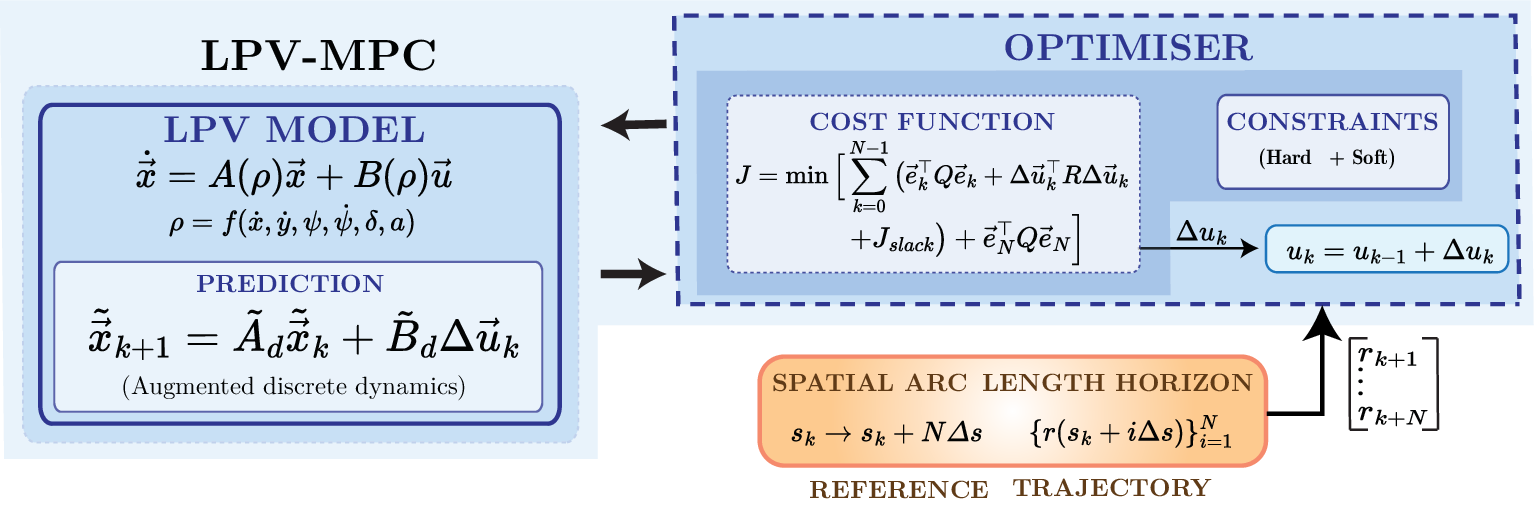}\vspace{-2mm}
  \caption{LPV-MPC closed-loop architecture. The measured state $\mathbf{x}_k$ is used to compute scheduling parameter $\rho_k$ (load-dependent cornering stiffness) and look up spatial reference $\mathbf{r}_k(s)$ from arc-length map. ACADOS SQP-RTI solver produces optimal increment $\Delta\mathbf{u}_k^*$, integrated to get absolute command $\mathbf{u}_k$ to be applied to F1TENTH Gym plant.}
  \label{fig:architecture}
\end{figure}

The LPV-MPC architecture is shown using a flowchart in Fig. \ref{fig:architecture}.\vspace{-4mm}
\vspace{-4mm}
\subsection{Linearisation and Continuous LPV Model}
The nonlinear plant dynamics in Eq.~\eqref{eq:dynamics} are linearised about current state $\bm{x}_k$ and previous control input $\bm{u}_{k-1}$ using scheduling vector $\bm{\rho_k}$ to get affine form as
\begin{equation}
\begin{matrix}
\dot{\bm{x_k}} = A(\bm{\rho_k})\,\bm{x_k} + B(\bm{\rho_k})\,\bm{u} + \bm{c}\\
\bm{y_k} \hspace{-1mm} = \hspace{-1mm} \begin{bmatrix} \dot{x_k}&\psi_k&X_k&Y_k    
\end{bmatrix}^\top \hspace{-2mm} = C(\bm{\rho_k})\bm{x_k} 
\end{matrix} ~
\text{where}~ \begin{matrix}
\bm{c} = &\begin{bmatrix}-\mu_r g& & ~~0& & ~~0& & ~~~0& & ~~~0& ~~~ 0\end{bmatrix}^\top \\   
\bm{\rho_k} =& \begin{bmatrix} \dot{x}_k& \dot{y}_k& \psi_k& \dot\psi_k& \delta_{k-1}& (a_\text{ctrl})_{k-1}\end{bmatrix}^\top
\end{matrix}
\label{eq:lpv_ct}
\end{equation}
The outputs that we are tracking are given by 
The system matrix \(A(\bm{\rho_k}) \in \mathbb{R}^{6\times6}\), \(B(\bm{\rho_k}) \in \mathbb{R}^{6\times2}\) and the control matrix are given \(C(\bm{\rho_k}) \in \mathbb{R}^{6\times4}\)by
\begin{equation}
A(\bm{\rho_k}) = \begin{bmatrix}
0&A_{12}&0&A_{14}&0&0\\
0&A_{22}&0&A_{24}&0&0\\
0&0&0&1&0&0\\
0&A_{42}&0&A_{44}&0&0\\
A_{51}&A_{52}&0&0&0&0\\
A_{61}&A_{62}&0&0&0&0
\end{bmatrix}; ~ B(\bm{\rho_k}) =\begin{bmatrix}
B_{11}&1\\B_{21}&0\\0&0\\B_{41}&0\\0&0\\0&0
\end{bmatrix};~ C(\bm{\rho_k}) = \begin{bmatrix}
1 & 0 & 0 & 0 & 0 & 0 \\
0 & 0 & 1 & 0 & 0 & 0 \\
0 & 0 & 0 & 0 & 1 & 0 \\
0 & 0 & 0 & 0 & 0 & 1
\end{bmatrix}
\end{equation}
where the elements of the matrix are given by
\begin{align*}
A_{12} &= \frac{C_f\sin\delta}{m\dot{x}}; && A_{42}= -\frac{C_f l_f\cos\delta - l_r C_r}{I_z\dot{x}}; && B_{11}= -\frac{C_f\sin\delta}{m};\\
A_{14} &= \frac{C_f l_f\sin\delta}{m\dot{x}}+\dot{y}; && A_{44}= -\frac{C_f l_f^2\cos\delta + l_r^2 C_r}{I_z\dot{x}}; && B_{21} = \frac{C_f\cos\delta}{m};\\
A_{22} &= -\frac{C_r+C_f\cos\delta}{m\dot{x}}; && A_{51}= \cos\psi; \quad A_{52} = -\sin\psi; && B_{12}= 1;\\
A_{24} &= -\frac{C_f l_f\cos\delta - C_r l_r}{m\dot{x}}-\dot{x};&& A_{61}= \sin\psi; \quad A_{62} = \cos\psi; && B_{41} = \frac{C_f l_f\cos\delta}{I_z}.
\end{align*}
Terms $C_f \equiv C_{f,\mathrm{dyn}}(\rho_k)$, $C_r \equiv C_{r,\mathrm{dyn}}(\rho_k)$ are updated every timestep via Eq.~\eqref{load_transfer}.

\subsection{Discretisation and State Augmentation}
The continuous model is discretised via forward Euler scheme with $ T_s$ = 20 ms (50 Hz). A zero-order hold is applied to the offset $\bm{c}$. The state $\bm{x_k}$ is augmented $\tilde{\bm{x_x}}$ to incorporate the previous control input $\bm{u_{k-1}}$, which penalises actuator increments, suppressing control chatter and protecting the servo hardware. The augmented discrete-time model is given by
\begin{align}\label{eq:augmented_dynamics}
&\underbrace{
\begin{bmatrix}\bm{x_{k+1}}\\\bm{{u}_k}\end{bmatrix}
}_{\normalsize\bm{\tilde{x}_{k+1}}}
=
\underbrace{
\begin{bmatrix}A_d & B_d\\\mathbf{0}&I\end{bmatrix}
}_{\tilde{A}_d}
\underbrace{
\begin{bmatrix}\textcolor{black}{\bm{x}_k}\\\textcolor{black}{\bm{u}_{k-1}}\end{bmatrix}
}_{\textcolor{black}{\tilde{\bm{x}}_k}}
+
\underbrace{
\begin{bmatrix}B_d\\I\end{bmatrix}
}_{\tilde{B}_d}
\Delta\bm{u_k}
+ \textcolor{black}{\tilde{\bm{c}}}, \qquad
\textcolor{black}{\tilde{\bm{c}} = \begin{bmatrix}T_s\bm{c}\\\mathbf{0}\end{bmatrix}},
\\\nonumber
& \text{where~} A_d(\rho_k) = I + T_s A(\bm{\rho_k}),\quad
B_d(\rho_k) = T_s B(\bm{\rho_k}),\quad C_d = \begin{bmatrix}
C & \bm{0}_{4\times 2}
\end{bmatrix}^\top \in \mathbb{R}^{4\times 8}. 
\end{align}

The absolute actuator commands are sequentially recovered as
\begin{equation}
\delta_k = \delta_{k-1} + \Delta\delta_k; \quad (a_{\text{ctrl}})_k = (a_{\text{ctrl}})_{k-1} + \Delta (a_{\text{ctrl}})_k. \end{equation}

\subsection{Spatial Horizon and Reference Generation}
The primary contribution of this work is parameterisation of prediction horizon in arc-length domain rather than time. At each control step, the current vehicle position is projected to pre-computed minimum-curvature raceline to identify the nearest waypoint index. The $N$-step reference sequence is then assembled by advancing $N$ steps along the curvilinear arc-length coordinate $s$. This yields a reference $\bm{r}_k$ invariant to vehicle temporal position, preventing misregistration where varying vehicle speeds shift reference relative to track geometry and also resolves the issue of curvature-induced index jumping at tight corners.

\begin{equation}
s_{i+1} = s_i + \max\bigl(v_{\mathrm{ref}}(s_i),\,v_{\min}\bigr)\,T_s, \qquad i = 0,\dots,N-1,
\label{eq:arclength}
\end{equation}
where a lower-speed floor \(v_{\min}\) prevents horizon stalling at low reference speeds.

\subsection{Cost Function and Constraints}
The MPC optimizes the following objective cost function:
\begin{align}\nonumber
&J = \min_{\Delta\vec{u},\,\vec{s}}
\left[
\sum_{k=0}^{N-1}
\Bigl(
\vec{e}_k^\top Q\,\vec{e}_k
+ \Delta\vec{u}_k^\top R\,\Delta\vec{u}_k
+ Z_u s_k^2 + z_u s_k
\Bigr)
+ \vec{e}_N^\top Q\,\vec{e}_N
\right]\text{subject to}\\\label{eq:cost}
&\begin{matrix}
\tilde{\bm{x}}_{\min}\le& \tilde{\bm{x}}_k \le \tilde{\bm{x}}_{\max}\\ 
\Delta\bm{u}_{\min}\le &\Delta\bm{u}_k \le \Delta\bm{u}_{\max}
\end{matrix}; \quad
\left(\frac{a_{x,k}}{a_{x,\text{lim}}}\right)^{\!2}
   + \left(\frac{a_{y,k}}{a_{y,\text{lim}}}\right)^{\!2}
   \le 1 + s_k \quad \text{and~} s_k \ge 0
\end{align}
In Eq. (\ref{eq:cost}), the error states, weights and limits are given by
\begin{align*}
\bm{e}_k &= \bm{r}_k - C_d\tilde{\bm{x}}_k
= [\dot{x}_{\mathrm{ref}}-\dot{x}~ 
    \psi_{\mathrm{ref}}-\psi~ 
    X_{\mathrm{ref}}-X~ 
    Y_{\mathrm{ref}}-Y]^\top; & N =& 20\\
a_{x,\text{lim}} &= \min\{a_{\max}, |a_{\min}|\}; \quad a_{y,k} = \dot{y}_k + \dot{x}_k\,\dot{\psi}_k;  & a_{y,\text{lim}} =& \mu\,g\\
Q=&\operatorname{diag}\left(Q_v, Q_\psi, Q_X, Q_Y\right) \in \mathbb{R}^{4 \times 4};  R=\operatorname{diag}\left(R_{\Delta \delta}, R_{\Delta a}\right) \in \mathbb{R}^{2 \times 2} & S=&Q.
\end{align*}

The friction ellipse is a soft constraint for dynamics to obey traction limit. This constraint can be relaxed via slack variable \(s_k\ge0\). The quadratic and linear penalties \(Z_u, z_u\) in the cost function drive the violation to zero, avoiding QP infeasibility during transient exceedance of friction limit. The hard bounds (enforced with no relaxation) are reported in Table~\ref{tab:constraints}. The fixed hand-tuned weight values used for baseline comparisons are listed in Table~\ref{tab:weights}.

Hard box constraints are enforced on all state and input channels using the ACADOS \texttt{idxbx} and \texttt{idxbu} bounds mapping defined in Table~\ref{tab:solver}. A soft nonlinear traction-ellipse constraint is applied to the combined acceleration.

\begin{equation}
\left(\frac{a_{\mathrm{ctrl}}}{6.73}\right)^2
+
\left(\frac{\ddot{y}+\dot{\psi}\dot{x}}{10.29}\right)^2
\leq 1 + s_k,\quad s_k \geq 0
\label{eq:traction_ellipse}
\end{equation}

This constraint is imposed via the slack variable $s_k$ penalised by $(Z_u, z_u)$ parameters in Eq.~\eqref{eq:cost}. The lateral term \(\ddot{y}+\dot{\psi}\dot{x}\) captures both centripetal and transient slip components of lateral acceleration, following directly from \(\ddot{y}\). 
The braking authority of physical platform and absolute grip ($\mu g$) govern the longitudinal and lateral acceleration limits of 6.73\,m/s$^2$ and 10.29\,m/s$^2$, respectively.\vspace{-3mm}
\begin{table*}[!htbp]
\centering
\footnotesize
\begin{minipage}[t]{0.5\textwidth}
\centering
\caption{MPC (fixed parameterisation).\label{tab:weights}}
\vspace{-0.4mm}\begin{tabular}{lll}
\toprule
\textbf{Symbol} & \textbf{Penalised quantity} & \textbf{Value} \\
\midrule
$Q_v, Q_\psi$              & Velocity and yaw error & 3.0, 50   \\
$Q_X, Q_Y$              & $X$, $Y$ position error & 50.0, 50.0  \\
$R_{\Delta\delta}$ & Steering increment          & 2000  \\
$R_{\Delta a}$     & Acceleration increment      & 10    \\
$Z_u$              & Traction slack (quadratic)  & $10^6$\\
$z_u$              & Traction slack (linear)     & $10^5$\\
\bottomrule
\end{tabular}
\end{minipage}
\hfill
\begin{minipage}[t]{0.425\textwidth}
\centering
\caption{State \& input constraints.}
\label{tab:constraints}
\begin{tabular}{lcccc}
\toprule
\textbf{Symbol} & \textbf{Lower} & \textbf{Upper} & \textbf{Unit}\\
\midrule
$\dot{x}$       &  0.0   &  9.0   & m/s      \\
$\dot{y}$       & $-1.5$ &  1.5   & m/s      \\
$\delta$        & $-0.42$&  0.42  & rad      \\
$a$             & $-6.73$&  7.2   & m/s$^2$  \\
$\Delta\delta$  & $-0.10$&  0.10  & rad/step \\
$\Delta a$      & $-0.50$&  0.50  & m/s$^2$/step\\
\bottomrule
\end{tabular}
\end{minipage}
\end{table*}\vspace{-10mm}
\begin{table}[!htbp]
\caption{ACADOS solver configuration.}
\label{tab:solver}
\centering
\footnotesize
\begin{tabular}{llll}
\toprule
\textbf{Parameter} & \textbf{Configuration} & \textbf{Parameter} & \textbf{Configuration} \\
\midrule
Horizon $N$       & 20 steps (0.40\,s) & Decision variable   & $\Delta\mathbf{u}_k\in\mathbb{R}^2$ \\
NLP solver          & SQP\_RTI & Control period      & 0.02\,s (50\,Hz) \\
QP solver           & PARTIAL\_CONDENSING\_HPIPM & State dimension     & $\mathbb{R}^8$ (augmented) \\
Integrator          & ERK (explicit Runge--Kutta) & Hessian             & Gauss--Newton \\
\bottomrule
\end{tabular}
\end{table}\vspace{-9mm}
\section{Results and Discussion}\label{sec:results}
\subsection{Experimental Setup}
The controller was run for a 97.1\,s session in 
F1TENTH Gym simulator \cite{f1tenth_gym} on a 33.15\,m indoor
racetrack (``VDL lab''), completing 14 laps at 50\,Hz (4857 control steps). The workstation hosts an NVIDIA RTX A5000 GPU and Intel
i9-12900KF CPU; solver timings are presented in context of
20\,ms control budget. The controller performance is summarised in Table \ref{tab:summary}.
\begin{table}[!htbp]
\caption{Summary of key performance metrics (laps 1--14).}
\label{tab:summary}
\centering
\footnotesize
\begin{tabular}{lllll}
\toprule
\textbf{Metric} && \textbf{Value} && \textbf{Unit} \\
\midrule
\multicolumn{3}{l}{\textit{Tracking}} \\
Speed (peak, mean)      && 7.73, 5.35  && m/s       \\
Overall CTE (mean, maximum, RMS) && 2.55, 9.18, 3.28  && cm        \\
Lap time (mean and $\sigma$ )                && 6.210, 10.4 && sec and millisec        \\
\bottomrule
\end{tabular}
\end{table}
\begin{figure}[!htbp]
  \centering
  \includegraphics[width=\textwidth]{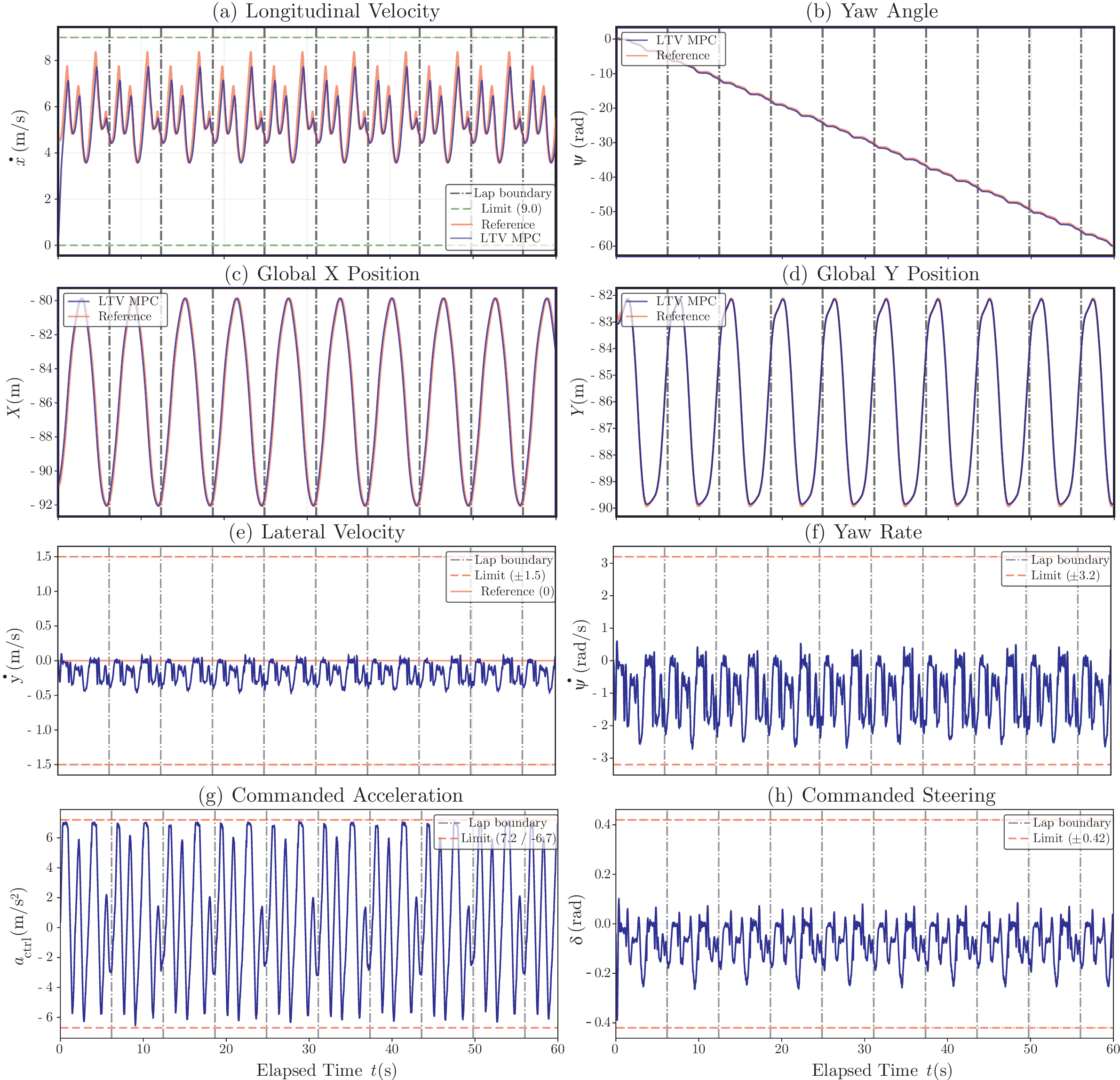}\vspace{-1.5mm}
  \caption{\textit{Tracking and lateral dynamics:}
    \textbf{(a)}~Velocity: Actual peaks at 7.73\,m/s,
    capping below kinematic reference peak (8.37\,m/s) due to 
    traction-ellipse constraint;
    \textbf{(b)}~Yaw angle: Tight head tracking throughout;
    \textbf{(c,d)}~Global $X$, $Y$: Macroscopic fidelity to 
    geometric race line; 
    \textbf{(e)}~Lateral velocity $\dot{y}$: Bounded to 0.467\,m/s;
    \textbf{(f)}~Yaw rate $\dot{\psi}$: Peak 2.73\,rad/s at tightest corner. \textit{Actuation dynamics:}
    \textbf{(g)}~Commanded acceleration: Full $[-6.70,+7.20]$\,m/s$^2$
    range exploited without violation;
    \textbf{(h)}~Commanded Steering: Much below $+$0.42\,rad limit. All responses satisfy hard constraints across 4857 steps.}
  \label{fig:tracking}
\end{figure}
\subsection{Tracking Accuracy}
Figure~\ref{fig:tracking} (a)-(d) shows the pose and velocity over a few laps. The mean cross-track error (CTE) was \textbf{2.55\,cm}, stabilising from lap\,1 onward in the range of 2.42--2.74\,cm with no degradation across 14 laps. The peak longitudinal speed was \textbf{7.73\,m/s} (92.4\,\% of the kinematic reference peak 8.37\,m/s); the 7.6\,\% shortfall arises from the traction-ellipse constraint (\ref{eq:traction_ellipse}) limiting straight-line acceleration to preserve lateral grip at corner entry. The mean lap time was \textbf{6.210\,s} with a small standard deviation of 10.4\,ms confirming the highly repeatable closed-loop behaviour. The lateral dynamics responses are shown in Figure~\ref{fig:tracking} (e),(f).

\subsection{Actuation and Constraint Adherence}
Figure~\ref{fig:tracking} (g),(h) presents the throttle and steering actuation commands. There were \textbf{zero hard-constraint violations} across all 4\,857 control steps. The steering angle reached its $+$0.42\,rad limit on 35 steps (0.72\,\%) during tight cornering; the full acceleration authority ($-6.70$ to $+7.20$\,m/s$^2$) was exploited without breach. The $R_{\Delta\delta}=2000$ penalty limits mean steering increment to \textbf{0.0124\,rad/step}, with the rate ceiling contacted on only 3.23\,\% of steps. Max. lateral velocity was 0.467\,m/s (31\,\% of  1.5\,m/s limit); peak yaw rate was 2.73\,rad/s.

\subsection{Solver Performance}
The SQP-RTI mean solver time was \textbf{0.813\,ms} (4.1\,\% of 20\,ms budget); 99th-percentile was 1.61\,ms (8.1\,\%); only 0.12\,\% steps exceeded 5\,ms consistent with OS scheduling jitter on the development hardware rather than solver instability; mean total loop time (with Python/ROS2 overhead) was 1.36\,ms (P99: 2.65\,ms).

\section{Conclusions}
\label{sec:conclusions}
We presented and validated a spatial-horizon LPV-MPC framework
for autonomous racing on F1TENTH platform. Continuous load-transfer scheduling captures handling-limit tyre dynamics within a convex QP, while arc-length horizon parameterisation eliminates temporal registration artefacts. A 14-lap, 97\,s campaign demonstrated a mean CTE of 2.55\,cm at
7.73\,m/s, a mean solve latency of 0.813\,ms, lap-time repeatability
of $\sigma=10.4$\,ms, and zero hard-constraint violations over 4857
control steps. In future, this deterministic baseline model can be augmented with a PPO-based reinforcement-learning weight scheduler and a multi-objective Bayesian optimisation loop, targeting a Pareto trade-off between tracking accuracy--aggressiveness--smoothness.

\noindent \textbf{Source code}: This can be accessed at: \url{https://github.com/gunashekhar-v/f1tenth-mpc-rl/tree/main/f1tenth_ws/src/lpv_mpc}

\bibliographystyle{spmpsci_unsrt}
\bibliography{References.bib}
\end{document}